\documentclass[10pt, conference]{IEEEtran}
\IEEEoverridecommandlockouts

\usepackage{cite}
\usepackage{amsmath,amssymb,amsfonts}
\usepackage{graphicx}
\usepackage{textcomp}
\usepackage{xcolor}
\def\BibTeX{{\rm B\kern-.05em{\sc i\kern-.025em b}\kern-.08em
    T\kern-.1667em\lower.7ex\hbox{E}\kern-.125emX}}

\usepackage{mathrsfs,siunitx}
\usepackage{url}
\usepackage{bm}
\usepackage{algorithm,algpseudocode}
\usepackage{booktabs}
\usepackage{empheq}
\usepackage{array}
\usepackage{multirow,multicol,comment}
\usepackage{stfloats}
\usepackage{nicefrac}
\usepackage{float}

\algrenewcommand\algorithmicindent{0.8em}

\newcommand{\sgn}{\mathop{\mathrm{sign}}\nolimits}

\makeatletter
\def\TableCaption#1{\def\@captype{table}\caption{#1}}
\makeatother

\makeatletter
\newcommand{\linebreakand}{%
  \end{@IEEEauthorhalign}
  \hfill\mbox{}\par
  \mbox{}\hfill\begin{@IEEEauthorhalign}
}
\makeatother

\begin{document}

\title{
Adversarial Vulnerabilities of Neural Audio Codecs in Waveform Reconstruction and Downstream Tasks

\thanks{This work was supported by JSPS KAKENHI under Grant JP23K28108.}
}

\author{\IEEEauthorblockN{
Tomoki Tanaka,\quad Natsuki Yoshino,\quad Kohei Yatabe
}
\IEEEauthorblockA{
\textit{Tokyo University of} \\ \textit{Agriculture and Technology (TUAT)}\\
Tokyo, Japan \\
s263838y@st.go.tuat.ac.jp, \{n-yoshino, yatabe\}@go.tuat.ac.jp}
\and
\IEEEauthorblockN{
Tomohiko Nakamura}
\IEEEauthorblockA{
\textit{National Institute of} \\ \textit{Advanced Industrial Science and Technology (AIST)}\\
Tokyo, Japan \\
tomohiko-nakamura@aist.go.jp}
}

\maketitle

\begin{abstract}
Neural audio codecs (NACs) achieve high-quality signal reconstruction at low bitrates and provide discrete representations for downstream tasks, such as automatic speech recognition (ASR).
As NACs can serve as a foundation for diverse audio-processing tasks, their adversarial robustness is crucial but remains insufficiently understood.
To assess the effects of adversarial perturbations on both NAC reconstruction and token-based downstream processing, we investigate white-box attacks in two settings: signal reconstruction and token-based ASR.
We generated task-specific adversarial examples using a projected gradient method and evaluated their effects.
Experimental results show that these examples degrade both reconstruction quality and ASR accuracy more severely than examples by uniform noise.
These findings highlight the importance of the robustness of both NACs and downstream systems using discrete representations.

\end{abstract}

\section{Introduction}
Neural audio codecs (NACs) are deep-learning-based audio compression systems that achieve high-quality reconstruction at low bitrates. 
They also produce discrete representations used as input tokens by downstream models such as automatic speech recognition (ASR).
Thus, NACs can serve as foundations for a wide range of audio-processing pipelines.

Owing to their versatility, ensuring the robustness of NACs against adversarial perturbations is crucial.
Deep neural networks are known to be vulnerable to small, intentionally designed input perturbations that induce substantial changes in their outputs \cite{bib:madry}.
Since NACs serve both as compression systems and as token extractors for downstream tasks, such perturbations may affect both signal reconstruction and downstream processing using NAC tokens. However, their adversarial robustness from these two perspectives remains insufficiently studied. Therefore, we investigate white-box adversarial attacks on NACs in two settings: signal reconstruction and token-based ASR.
Assuming full access to the target models and their parameters, we generate task-specific adversarial examples using a projected gradient method \cite{bib:kurakin}. 

\section{Attacks via Projected Gradient Method}
Let $\bm{x}$ denote an original signal and $\widetilde{\bm{x}}=\bm{x}+\bm{\delta}$ denote its adversarial counterpart, where $\bm{\delta}$ is an additive perturbation. We construct an adversarial example by maximizing an objective function $\mathcal{L}(\widetilde{\bm{x}},\bm{x})$ that measures the discrepancy between the outputs obtained from $\widetilde{\bm{x}}$ and $\bm{x}$. Let $\bm{\delta}^{(t)}$ denote the perturbation at iteration $t$. A projected gradient update based on the sign of the gradient is given by
\begin{equation}
\bm{\delta}^{(t+1)} = P_{\mathcal{C}} \left( \bm{\delta}^{(t)} + \alpha \sgn \left( \nabla_{\bm{\delta}^{(t)}} \mathcal{L} \left( \bm{x}+\bm{\delta}^{(t)},\bm{x} \right) \right) \right), 
\label{eq:attack_update}
\end{equation} where $\alpha$ is the step size and $P_{\mathcal{C}}$ denotes the projection onto the feasible set $\mathcal{C}$ \cite{bib:kurakin}. In this study, $\mathcal{C}$ constrains the amplitude of the perturbation relative to that of the original signal.

\section{NAC Downstream Tasks and Attack Objectives}
\begin{figure}[t]
\centering
\includegraphics[width=\linewidth]{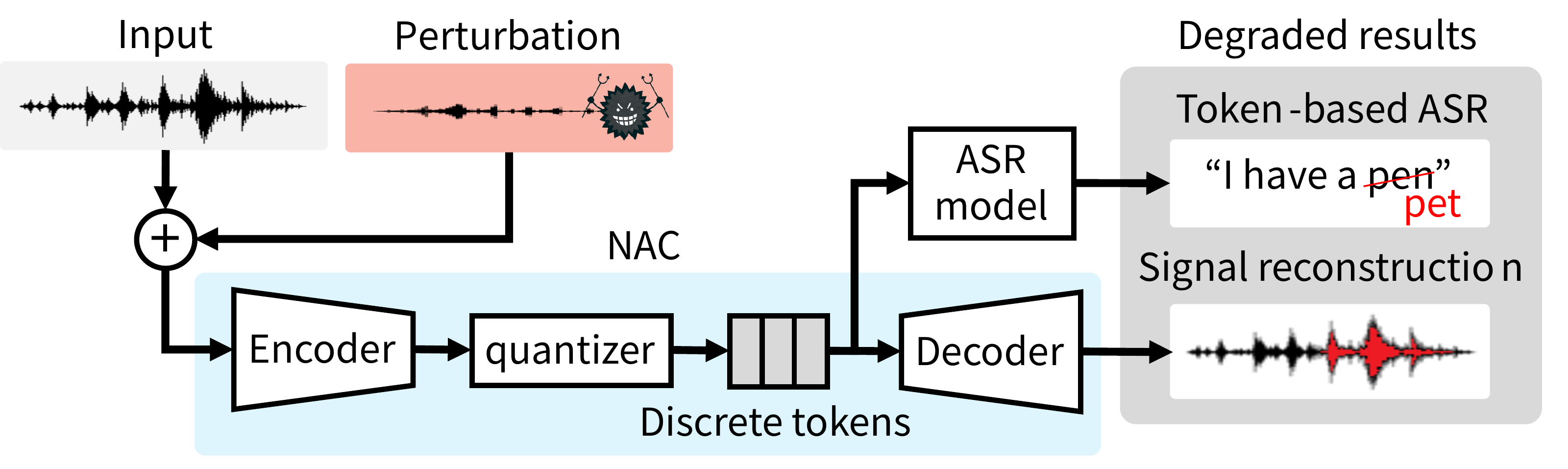}
\caption{Overview of the NAC architecture and attacks considered in this study. Performance degradation caused by adversarial examples shown in red: degraded transcriptions in ASR and lower quality in reconstruction. }
\label{fig:attack}
\end{figure}
Fig.~\ref{fig:attack} illustrates the NAC architecture and attack settings considered in this study. An NAC consists of an encoder $E(\cdot)$, a quantizer $Q(\cdot)$, and a decoder $D(\cdot)$. The encoder compresses an input signal to a latent representation, and the quantizer approximates this representation using vectors selected from finite codebooks. The resulting discrete representations are then passed to the decoder to reconstruct the input signal. By jointly training these components to minimize a reconstruction loss, an NAC can achieve high-quality reconstruction at a low bitrate.
The discrete representations produced by the quantizer can also serve as input tokens for downstream models such as ASR.
An adversarial perturbation added to the input signal may therefore affect both signal reconstruction and representations processed as tokens by the downstream model.
To evaluate these effects, we consider attacks on signal reconstruction and token-based ASR. In both settings, we assume a white-box adversary with full access to the architectures and parameters of the models required to compute the attack objective.

\subsection{Objective Function for Signal Reconstruction Attack}
For signal reconstruction, we design a perturbation such that the signal reconstructed from the adversarial input $\widetilde{\bm{y}} = D\left(Q\left(E\left(\widetilde{\bm{x}}\right)\right)\right)$ differs from the original $\bm{x}$.
To measure this discrepancy at multiple time-frequency resolutions, we define the attack objective using a multi-resolution STFT loss: 
\begin{equation} \mathcal{L}_{\mathrm{rec}} \left( \widetilde{\bm{x}},\bm{x} \right) = \sum\nolimits_{r\in\mathcal{R}} \left\| \left| \mathrm{STFT}_{r}(\bm{x}) \right| - \left| \mathrm{STFT}_{r}(\widetilde{\bm{y}}) \right| \right\|_{1}. 
\label{eq:rec_objective}
\end{equation}
The perturbation is iteratively updated to maximize $\mathcal{L}_{\mathrm{rec}}$. Here, $\mathcal{R}$ denotes the set of STFT configurations, $\|\cdot\|_1$ is the $\ell_1$ norm, $|\cdot|$ denotes the element-wise absolute value, and $\mathrm{STFT}_{r}(\cdot)$ denotes the STFT computed using configuration $r$. We use Gaussian windows of multiple lengths to construct $\mathcal{R}$.

\subsection{Objective Function for token-based ASR Attack}
For token-based ASR, 
let $\bm{z_q}=Q(E(\bm{x}))$ and $\widetilde{\bm{z_q}} = Q(E(\widetilde{\bm{x}}))$ denote the quantized representations obtained from the original and adversarial signals, respectively. 
A perturbation that changes these representations can alter the input to the ASR model and thereby degrade its recognition accuracy. We therefore define the attack objective as the negative absolute cosine similarity between the representations:
\begin{equation}
\mathcal{L}_{\mathrm{ASR}}(\widetilde{\bm{x}}, \bm{x})=-\left|\frac{\langle\bm{z_q}, \widetilde{\bm{z_q}}\rangle}{\|\bm{z_q}\|_2 \|\widetilde{\bm{z_q}}\|_2}\right|
\label{eq:asr_objective}
\end{equation}
and maximize it iteratively. Here, $\|\cdot\|_2$ denotes the $\ell_2$ norm, and $\langle\cdot,\cdot\rangle$ denotes the inner product.

\section{Experiments}
We evaluated the proposed attacks on signal reconstruction and token-based ASR. 
In both settings, gradients through the quantizer were approximated using a straight-through estimator \cite{bib:STE}.
Each adversarial perturbation was generated via 10,000 iterations with a step size of $\alpha=5.0\times10^{-3}$. The perturbation was constrained as $\|\bm{\delta}\|_{\infty} \leq 0.05\,\mathrm{RMS}(\bm{x})$ where $\|\cdot\|_\infty$ denotes the $\ell_\infty$ norm, and $\mathrm{RMS}(\bm{x})$ denotes the root-mean-square amplitude of the original signal $\bm{x}$. As a baseline, we added uniform noise satisfying the same amplitude constraint.

\subsection{Attack on Signal Reconstruction}
\begin{figure}[t]
\centering
\includegraphics[width=0.887\linewidth]{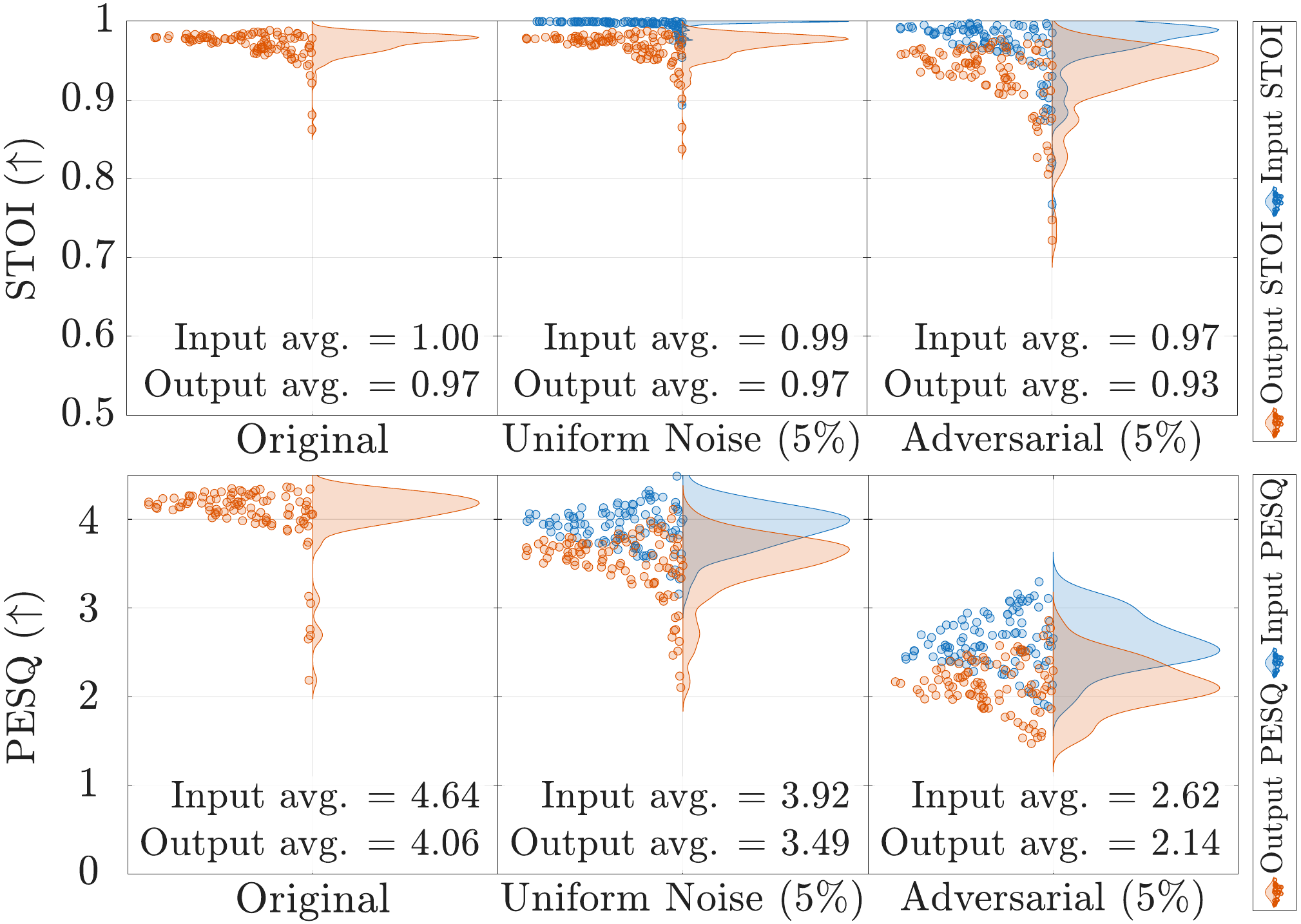}
\caption{
Distributions of STOI and PESQ scores for the input (blue) and the corresponding reconstructed signals (orange). From left to right, the conditions are clean input, uniform noise with an RMS amplitude of 5\% relative to the input, and adversarial perturbations under the same constraint. The mean scores for the input and reconstructed signals are shown below each plot.
}
\label{fig:STOI_PESQ}
\end{figure}

We first evaluated the attack on signal reconstruction.  We used Descript Audio Codec \cite{bib:dac} (DAC) trained at a 44.1~kHz sampling rate as the target NAC.
We chose 100 utterances from the mic2 recordings of the VCTK Corpus \cite{bib:VCTK} and generated adversarial examples. 
Reconstruction quality was evaluated using short-time objective intelligibility (STOI) and  perceptual evaluation of speech quality (PESQ). 
Results shown in Fig.~\ref{fig:STOI_PESQ} indicate that adversarial examples degraded STOI and PESQ scores considerably more than uniform noise additions. 

\subsection{Attack on token-based ASR}
Next, we evaluated attacks on token-based ASR. DAC trained at 24 kHz served as the NAC front-end.
The ASR model comprised a 50M-parameter Conformer trained with connectionist temporal classification (CTC) loss on the train-clean-360 set of LibriTTS-R~\cite{bib:LibriTTS-R}. It received DAC tokens as input and predicts transcriptions using Whisper tokenizer vocabulary.
We generated adversarial examples from 100 utterances in the LibriTTS-R test set and evaluated them using word error rate (WER) and character error rate (CER).
As shown in Table~\ref{tab:asr_result}, adversarial examples increased WER and CER by 16.6 and 14.0 points, respectively, over uniform noise.

\section{Conclusion}
This paper investigated white-box adversarial attacks on NACs in signal reconstruction and token-based ASR.
Task-specific perturbations degraded both reconstruction quality and ASR accuracy more severely than uniform noise.
These results indicate that vulnerabilities in an NAC can affect both its reconstructed output and downstream models using its discrete representations.
Future work will analyze the contributions of individual NAC components to these vulnerabilities and develop defenses to improve robustness.
\begin{table}[t]
\centering
\TableCaption{WER and CER for each condition in token-based ASR}
\begin{tabular}{>{\raggedleft}p{4.4em}|>{\centering}p{6.1em}|>{\centering}p{6.1em}|>{\centering}p{6.1em}}
\hline
Metric & Original & Uniform Noise & Adversarial \tabularnewline
\hline
WER (\%) & 41.4 & 54.1 & 70.7 \tabularnewline
CER (\%) & 22.6 & 32.3 & 46.3 \tabularnewline
\hline
\end{tabular}
\label{tab:asr_result}
\end{table}

\end{document}